\documentclass{iopjournal}

\usepackage[T1]{fontenc}
\usepackage[utf8]{inputenc}
\usepackage{amsmath,amssymb}
\usepackage{booktabs,longtable,array}
\usepackage{enumitem}
\usepackage[dvipsnames]{xcolor}
\usepackage{tikz}

\usetikzlibrary{calc,arrows.meta,backgrounds,fit}
\usepackage[numbers,sort&compress]{natbib}

\usepackage{graphicx}

\newif\ifdraft
\drafttrue

\newcommand{\KH}{Kramers--Henneberger}
\newcommand{\PF}{Pauli--Fierz}
\newcommand{\ahat}{\hat{\boldsymbol{\alpha}}}
\newcommand{\NJP}{New J.\ Phys.}

\setlist[itemize]{itemsep=2pt,topsep=3pt}
\setlist[enumerate]{itemsep=2pt,topsep=3pt}

\begin{document}
	\title{The quantum \KH{} transformation under different names: a historical perspective}
	
	\author{Ákos Gombkötő$^{1}$\orcid{0000-0002-4054-9060}
		,Sándor Varró$^{2}$\orcid{0000-0002-7246-7369}	} 
	
	\affil{$^1$HUN-REN Wigner Research Centre for Physics, Konkoly-Thege M.  \'{u}t 29-33, H-1121 Budapest, Hungary}
	
	\affil{$^2$ELI ALPS, The Extreme Light Infrastructure ERIC, Wolfgang Sandner u. 3., 6728 Szeged, Hungary} 
	
	\email{gombkoto.akos@wigner.hun-ren.hu,varro.sandor@eli-alps.hu
	}
	
	
	
	\begin{abstract}
		\noindent
		Motivated by the recent promotion of the quantum version of the \KH{} (KH) transformation by Arg\"uello-Luengo \emph{et al.}, we trace the history of this construction: a displacement unitary, generated by the particle momentum, that shifts the particle coordinate by an operator-valued quiver amplitude. The construction is older than the KH label suggests and has been developed under many other names. Its roots lie in the infrared dressing developed by Bloch and Nordsieck (1937) and the transformation of Pauli and Fierz (1938) and Kramers (1938,1948). We identify distinct lines of development: quantum electrodynamics (Power and Thirunamachandran 1975); strong-field quantum optics (Berson 1969; Bergou and Varr\'o 1981); and cavity QED (Ashida, \.{I}mamo\u{g}lu and Demler 2021). A related branch is the polaron literature (Lee, Low and Pines 1953), in which the coordinate-conditioned dual appears.
		Several authors have independently recognised an equivalent transformation as the quantum analogue of the KH transformation, yet the common structure was repeatedly forgotten. 
		We clarify the terminology, survey applications across these research areas, and examine questions of historical priority.
		
	\end{abstract}
	
	\section{Introduction}
	
	Arg\"uello-Luengo, Rivera-Dean, Stammer, Ciappina and Lewenstein \cite{AL26} have recently put forward a quantum version of the classical \KH{} (KH) transformation.
	They consider a particle in a trap, with both the particle and trap positions quantised. The inherent microscopic jitter of the trap is then incorporated by replacing the  displacement parameter $\boldsymbol\alpha(t)$ with an operator $\ahat$, the quantised trap position.
	Working with what they call the inverse KH transformation, they obtain a transformed Hamiltonian containing an effective field operator with QED-type corrections. 
	That paper is not the only one to characterise the emerging physics as \emph{terra incognita}.
	
	Indeed, almost all the KH-related works cited in \cite{AL26} use a displacement with a classical external parameter. The quantised KH frame, however, has a longer history.
	This review provides a terminological map connecting the alternative nomenclature to the KH frame for the contemporary quantum-attophysics community. It also traces the lineage of the construction, developed over many decades by different researchers under different names, and briefly reviews the relevant quantum-attophysics, cavity-QED and polaritonic-chemistry literature.

	\section{The common construction of the quantum KH transformation} \label{sec:map}
	This review focuses on momentum-conditioned transformations acting on a quantum particle coupled to a quantised field. These are generated by a common displacement-like unitary operator:
	\begin{equation}
		\hat U=\exp\!\Big[\tfrac{\mathrm i}{\hbar}\,\hat{\mathbf p}\cdot\ahat\Big],
		\qquad \hat U\,\hat{\mathbf r}\,\hat U^\dagger=\hat{\mathbf r}+\ahat,
		\label{eq:U}
	\end{equation}
	(sign conventions vary between papers). Here $\ahat$ is linear in the field-mode operators $\hat a_k,\hat a_k^\dagger$ and commutes with the particle canonical variables. 
	$\hat U$ acts as a displacement operator for the field, displacing each field mode by an amount proportional to $\boldsymbol\varepsilon_k\!\cdot\hat{\mathbf p}$, where $\boldsymbol\varepsilon_k$ is the polarisation vector of the mode.

	\subsection{Terminology}
	\label{sec:vocab}
	
	The phrase ``\KH{} transformation'' entered routine use only gradually. In the 1970s the transformation was primarily called the ``space-translation method'', the name used by Power and Thirunamachandran~\cite{PT75}, Knight~\cite{Kn77} and, in his comment, Ehlotzky~\cite{Ehl81}. Ferrante and Leone~\cite{PRA26} spoke of the ``\KH{} space-translation method'' in 1982.
	The compound name gained further usage in high-frequency atomic stabilisation programme of Gavrila and Kaminski \cite{GavKam84,vdRKG88}.
	By 1988 the \KH{} label had appeared in article titles, including that of Bhatt, Piraux and Burnett~\cite{BPB88}, and it was used again by Reed and Burnett~\cite{RB90} in 1990.
	
	Beyond this terminological drift, related mathematical structures are known under many different names across research communities (Table~\ref{tab:vocab}), which is a potential source of confusion. Sometimes the transformation has been used without a specific name, the resulting solutions being labelled instead, e.g., quantum (Gordon--)Volkov states. These are discussed in Sec.~\ref{sec:genealogy}.
	
	\begin{table}[ht]
		\centering
		\small
		\caption{Related constructions associated with the quantum \KH{} transformation}
		\label{tab:vocab}
		\begin{tabular}{@{}
				>{\raggedright\arraybackslash}p{5.1cm}
				>{\raggedright\arraybackslash}p{9.3cm}
				@{}}
			\toprule
			Term & Context and usage 
			\\
			\midrule
			Bloch--Nordsieck model/dressing & Electron velocity replaced by a c-vector in the Dirac equation of motion. Infrared divergence and soft photons. 
			\\[2pt]\midrule 
			\PF{(--Kramers)} transformation & 
			Same initial context as Bloch--Nordsieck. Identified as the quantum analogue of KH later. Also used, in a different sense, in mathematical physics and polaritonic chemistry.  
			\\[2pt]\midrule 
			\KH{} transformation/frame & Classical strong-field atomic physics; the name entered standard use gradually 
			\\[2pt]\midrule 
			Space-translation method & Henneberger-type translation. Quantised generalisation developed by Power and Thirunamachandran. 
			\\[2pt]\midrule 
			Asymptotic-decoupling / (AD) frame / polaron frame & Used in cavity QED and waveguide QED. Relatively recent terminology. 
			\\		\bottomrule
		\end{tabular}
	\end{table}
	
	Note that the term ``\PF{}'' can refer to three distinct objects: the less well-known unitary transformation introduced in 1938; a different, coordinate-conditioned unitary; and the non-relativistic QED Hamiltonian (the ``\PF{} Hamiltonian''), a standard object in mathematical physics and polaritonic chemistry. The latter is what searches for ``\PF{}'' primarily return.
	Likewise, ``space translation'' and ``momentum
	translation'' are sometimes used interchangeably, while in
	other contexts they denote distinct steps within more general
	transformations.
	
	The five terms in Table~\ref{tab:vocab} are taken up below.  For each, we explain its connection to Eq.~(\ref{eq:U}).
	
	\subsubsection{Bloch--Nordsieck model/dressing}
	Bloch and Nordsieck gave an exact treatment of the electron coupled to a quantised radiation field \cite{BN37,N37}. In the Dirac equation of that system they replaced the  velocity (matrix vector) operator $c\hat{\boldsymbol\alpha}$ by a c-number velocity vector $\mathbf u$, and solved the resulting equation by applying displacement operators of the form
	$\exp\!\big[g\,(\mathbf u\cdot\boldsymbol\varepsilon)\,(\hat a^\dagger-\hat a)\big]$.
	Comparing this with Eq.~(\ref{eq:U}) shows that the Bloch--Nordsieck construction is the same displacement, with the electron momentum operator replaced by a prescribed c-number counterpart. The quantum KH unitary is what remains when no such replacement is made.

	\subsubsection{Pauli-Fierz transformation} 
	In the Pauli-Fierz paper \cite{PF38}, the vector potential entering the minimal-coupling Hamiltonian is written as
	$\tfrac{e}{mc}\mathbf A= \sum_s \hbar\omega_s \mathbf a_s [ P_s \cos(\mathbf k_s\!\cdot\!\mathbf x) + Q_s \sin(\mathbf k_s\!\cdot\!\mathbf x) ]$,
	so that $H=\tfrac{\mathbf p^2}{2m}- \sum_s \hbar\omega_s\, \mathbf a_s\!\cdot\!\mathbf p\, P_s + V(\mathbf x) + \sum_s \tfrac{\hbar\omega_s}{2}(P_s^2 + Q_s^2)$.
	The transformation
	\begin{equation}\label{paulifierz}
		\mathbf x = \mathbf x' - \hbar \sum_s \mathbf a_s Q_s, \qquad
		\mathbf p = \mathbf p', \qquad
		Q_s = Q_s', \qquad
		P_s = P_s' + \mathbf a_s\!\cdot\!\mathbf p
	\end{equation}
	turns this into $H=\tfrac{\textbf{p}^2}{2m}- \sum_s \tfrac{\hbar\omega_s}{2} (\textbf{a}_s\!\cdot\!\textbf{p})^2 + V(\textbf{x} - \hbar \sum_s \textbf{a}_s Q_s) + \sum_s \tfrac{\hbar\omega_s}{2}(P^2_s + Q^2_s)$.
	Fring, Kostrykin and Schrader~\cite{FKS96}, and, independently, Frasca~\cite{Fra00} and Ivanov and Kheifets~\cite{IK05a,IK05b}, identify Eq.~\eqref{paulifierz} as the quantum analogue of the \KH{} transformation. Frasca showed that, in the large-photon-number limit, it reduces to the KH transformation.
	This equivalence holds, however, at the level of the unitary operator only, not for the transformed Hamiltonian: the diamagnetic $\mathbf A^2$ term enters the KH transformation only through its ponderomotive contribution \cite{ADI21}. 
	By contrast, in the mathematical-physics literature, the
	term ``\PF{} transformation'' often denotes a different,
	coordinate-conditioned unitary of the form
	$e^{-\mathrm i gF(\mathbf x)}$
	\cite{Sig11,Spohn04}.

	\subsubsection{Kramers--Henneberger transformation/frame} The KH transformation is the classical-field counterpart
	of Eq.~(\ref{eq:U}): replacing the operator $\ahat$ with
	its classical value $\boldsymbol\alpha(t)$ yields it \cite{Hen68}.
	The corresponding quantised  transformation, discussed above, predates Henneberger's classical transformation.
	The monograph of Mittleman \cite{Mit93}, which consistently uses the name ``Kramers transformation'', treats high-order harmonic generation with the KH-averaged potential. The term \KH{} continued to be used in the atomic-stabilisation programme of Gavrila carried forward by Pont and others \cite{GavKam84,vdRKG88,Gavrila,Pont,EK93,Gel95}.
	We note that for a two-level system the momentum operator can be represented through Pauli matrices, and inserting these in place of $\hat{\mathbf p}$ generates a unitary analogous to the \KH{} transformation. Analytical studies of two-level HHG use this transformation (see, e.g., Di Piazza, Fiordilino and Mittleman \cite{DFM01}).

	\subsubsection{Space-translation method} 
	Henneberger's space translation is a classical-field method,
	as mentioned above \cite{Hen68}. Power and Thirunamachandran
	generalised it to include a radiation field treated as part of the dynamical system \cite{PT75}. This quantised generalisation contains the quantum KH transformation.

	\subsubsection{Asymptotically decoupled frame} 
	Ashida \emph{et al.}\ use $\hat U=\exp[-i\xi_g\int dx\,\hat\psi^\dagger_x(-i\partial_x)\hat\psi_x\,\hat\pi]$, 
	which is generated by the electron momentum density coupled
	to an operator-valued field quadrature and shifts the
	electron coordinates by $\xi_g\hat\pi$ \cite{ADI21}.
	This has the form of Eq.~(\ref{eq:U}), with the particle
	momentum replaced by the electron momentum density.
	Taylor, Weight and Huo likewise note the resemblance of
	the (phase-rotated) AD Hamiltonian to the KH representation
	\cite{TWH24}.
	The same construction is referred to as the asymptotic
	decoupling transformation, the asymptotically decoupled (AD)
	frame, or the AD Hamiltonian \cite{ADI21,AIKD22}.
	Both Ashida \emph{et al.}\ \cite{ADI21} and Taylor \emph{et al.}\ \cite{TWH24} compare this frame with the Lee--Low--Pines transformation, which we regard as a loose analogy.
	
	\bigskip	
	
	The coordinate-conditioned constructions, such as the Power--Zienau--Woolley transformation \cite{ADI21}, the Lee--Low--Pines transformation \cite{DA09} and the generalised Pauli--Fierz transformation \cite{FS14,Sig11}, form a dual class that is not the subject of this paper. We mention them here only to distinguish them from the momentum-conditioned construction.
	
	\section{Genealogy}
	\label{sec:genealogy}

	The unitary of Eq.~(\ref{eq:U}), or the closely related transformations listed in Table~\ref{tab:vocab}, has produced results in several branches of physics, often without the KH label.
	This section traces the historical lines along which the construction was used, grouping the works by logical content and, where a continuous institutional or personal tradition exists, by school or programme.
	Statements from Sec.~\ref{sec:map} are only recalled briefly, where appropriate. The works that use the momentum-conditioned unitary itself are discussed in more detail than their predecessors and than coordinate-conditioned duals.


	\subsection{Origins}
	\label{sec:origins}
	
	The origins of the construction traced here are
	theoretical rather than experimental: the methods were in place before the experimental physics that made them prominent.    
	High-order multiphoton processes became accessible to experiment after the invention of the laser in 1960, and their interpretation required nonperturbative methods that treat the interaction of the electrons with the laser field exactly.
	Subsequent treatments, such as those of Bebb and Gold \cite{BG66}, remained perturbative. The nonperturbative methods are, in fact, older: they stem from the early paper of Volkov \cite{Volkov1935} (1935), and from Kramers's Solvay report \cite{K50} (1948), which cites Bloch and Nordsieck \cite{BN37} and Pauli and Fierz \cite{PF38}, and credits Opechowski \cite{Och41}.
	The construction now called the quantum Kramers--Henneberger transformation had already been introduced by this point, though not under that name.
	Kramers's method was developed further and applied by his student van Kampen, for a thorough treatment of light scattering \cite{vK51}.

	\subsubsection{Soft photons}
	The soft-photon line started from the divergence problem that appears when radiative corrections to processes such as the scattering of an electron in an atomic field or the emission of a $\beta$-ray are expanded perturbatively.
	Bloch and Nordsieck set out to treat it by taking the simultaneous emission of many soft photons into account exactly \cite{BN37}.
	Their result for the emitted energy is finite, in contrast to the infinite energy delivered by the perturbation theory applied previously.
	Considering the scattering $\mathbf u\to\mathbf v$ of the electron on a potential $V(\mathbf r)$, they found that the spontaneous radiation has a Poisson photon-number distribution in each mode, and that the expectation value of the total emitted radiant energy coincides with the result from classical electrodynamics.
	In the following paper, Nordsieck gave the non-relativistic, Schr\"odinger-equation counterpart and analysed electron scattering accompanied by radiation in detail, in terms of the usual scattering amplitudes \cite{N37}.
	The two papers may be considered the first nonperturbative treatments of an electron interacting with the whole assembly of plane-wave modes of the quantised electromagnetic radiation.
	According to Varr\'o \cite{Var21}, the matrix elements of the displacement operator between photon-number states were first published by Bloch and Nordsieck, and Glauber and Schwinger were partly motivated by that work \cite{Gla51,Sch53}.
	We note that the Bloch–Nordsieck model has received a considerable interest in quantum field theory later. In the book by Bogoliubov and Shirkov \cite{BogShir80} a chapter is devoted to this subject, and it is a subject of ongoing research (see e.g. \cite{JakMati12}).
	
	\subsubsection{The Pauli-Fierz transformation}
	Pauli and Fierz recast the infrared problem of Bloch and Nordsieck as an exact transformation of the full electron--field Hamiltonian \cite{PF38}.
	They considered a charged body of finite extension, hoping that a finite size would smooth the divergence of the energy-loss spectrum.
	They found that the infinity is removed, and that the radiationless deflections of the usual theory appear with a finite, very small energy loss; but the behaviour of the spectrum depends so strongly on the extension of the body that the result cannot be applied directly to real electrons \cite{PF38}.
	
	In mathematical physics the \PF{} model denotes the non-relativistic QED Hamiltonian, and the name of the transformation is attached to coordinate-conditioned (momentum-translating) unitaries, which are \emph{not} of the form of Eq.~(\ref{eq:U}).
	In their work on confined particles, Bach, Fr\"ohlich and Sigal introduce a \PF{} transformation attributed to Pauli and Fierz \cite{BFS98}, which became a standard tool in mathematical QED \cite{Spohn04}.
	In Sigal's notes the standard \PF{} transformation is $e^{-\mathrm igF(\mathbf x)}$~\cite{Sig11}, and
	generalised versions were introduced by Faupin and Sigal \cite{FS14}.
	Quantum-optical textbooks, in contrast, use the name in the momentum-conditioned form as in \cite{PF38}: Cohen-Tannoudji, Dupont-Roc and Grynberg title a corresponding section ``Generalization to a quantized field: the Pauli--Fierz--Kramers transformation'' \cite{CDG89}, and a complement of their second book is devoted to radiative corrections ``in the Pauli--Fierz representation'' \cite{CDG92}.

	
	\subsubsection{Identification of Pauli-Fierz as quantum \KH}
	In the atomic strong-field literature, Fring, Kostrykin and Schrader, working on stabilisation bounds, noted that a corresponding transformation to \KH{} had been introduced by Pauli and Fierz \cite{FKS96}. Later, apparently independently, the same identification was made by Frasca \cite{Fra00} and by Ivanov and Kheifets \cite{IK05a}.
	Frasca showed that the \PF{} transformation reduces to the KH transformation for a large number of photons, and that the leading-order wave function in the transformed picture is an entangled atom--field state \cite{Fra00}.
	Ivanov and Kheifets used a Lippmann--Schwinger description of multiphoton ionisation with a quantised field \cite{IK05a,IK05b}.
	For a single mode they write the transformation explicitly as $\mathbf r=\mathbf r'+(a/\omega)\hat Q$, $\hat P=\hat P'-a\,\mathbf p'/\omega$, a form they attribute to Csanak and Collins \cite{CC93}. This is a momentum-conditioned shift of the particle coordinate by a field quadrature, that is, Eq.~(\ref{eq:U}).
	The quantum-analogue reading was later repeated, without reference to the \PF{} transformation, by Varr\'o (``quantum analogon'' of the KH space-translated potential) \cite{Var21} and by Zezyulin \emph{et al.}\ (``quantized analogue of the Kramers--Henneberger transformation'') \cite{Zez22}.

	\subsubsection{Contributions of Kramers and Opechowski}
	Kramers presented the problem of charged particles coupled to a radiation field, in a paper read at the Galvani congress in Bologna in 1937 and printed in the Nuovo Cimento in February 1938 \cite{K38}. He developed it in his Solvay report of 1948 \cite{K50}.
	The aim was a complete treatment of the non-relativistic electron coupled to the quantised radiation field. Oppenheimer, in his report to the same Solvay Council, describes this problem as ``solved by Kramers and Bethe'' \cite{Opp48}.
	During the discussion of the report, Oppenheimer emphasised several times that this procedure applies only in the electric-dipole approximation.
	
	In the electric-dipole approximation, Kramers brings the equations of motion into canonical form with a coordinate $\mathbf R_1=\mathbf R+(e/m)\mathbf Z_1$, where $\mathbf Z_1$ is the Hertz vector of the external, quantised field. Correspondingly, the potential is of the form $U(\mathbf R_1-(e/m)\mathbf Z)$, which he expands in powers of $e$, crediting the term linear in $e$ to Opechowski \cite{Och41}.
	This results in the quantised, space-translated Hamiltonian, written down two decades before Henneberger's classical method; the classical KH frame thus has a quantised-field ancestry in Kramers's own work.
	Kramers connects it with Bloch--Nordsieck, listing Pauli--Fierz beside it as a related treatment of the light quanta carried along by the moving electron \cite{K50}.
	The KH literature \cite{IK05a,Var21,Zez22,AL26} often cites Kramers's \emph{Collected Scientific Papers}, edited by Casimir \cite{KCP}.
	
	\subsubsection{A semiclassical side line: low-frequency laser-assisted scattering}
	A separate line leads from Low's theorem \cite{Low58} and the classical-limit analysis of Brown and Goble \cite{BG68} to the Kroll--Watson low-frequency approximation \cite{KW73}. 
	Kroll and Watson were concerned with multiphoton energy exchange in electron scattering in a strong low-frequency field, and expressed the cross sections \cite{KW73}. 
	Kelsey and Rosenberg \cite{KR79} reproduced and extended the approximation, and Rosenberg also noted that Low's bremsstrahlung approximation is a limiting case of his result \cite{Ros79}. 
	Semiclassical in origin, the line reaches the quantised frame only through the Bergou--Ehlotzky treatment (Sec.~\ref{sec:budapest}), which recovered the low-frequency theorem from the quantised field treatment, at the level of the first two Born terms, in the limit of an infinite number of photons \cite{BE86}.

	\subsection{Quantised Gordon--Volkov states}
	\label{sec:volkov}
	The Volkov solution is the exact solution for an electron in a classical plane wave.
	The motivation of this line was to determine whether the exact treatment survives when the field is quantised, a question that became practical with the introduction of intense, coherent beams of lasers.
	Keldysh presented the non-relativistic Volkov state (Eq.~(6) of \cite{K65}) without explicitly referring to Volkov's 1935 paper \cite{Volkov1935}, presumably because the latter gives a solution of the Dirac equation.
	Bebb and Gold devoted only two sentences on Keldysh’s theory on multiphoton ionization: “Keldysh has written a semiclassical theory of multiphoton ionization. He extends Oppenheimer’s perturbation theory of tunneling in static fields to the optical-frequency regime.” Here Bebb and Gold did not mention the nonperturbative character of the Keldysh theory, even though the above-threshold ionisation amplitudes are already present in the Fourier expansion of these Volkov states.
	The composite designation (``Keldysh--Faisal--Reiss'') reflects later consolidation rather than a common point of origin \cite{Fai73,Rei80}. For further review see e.g.
	Popov \cite{Pop04,Popruz2014}.

	\subsubsection{Early solutions}
	The search for and application of exact solutions for an electron coupled to a quantised plane-wave mode, starts in the 1960s.
	Kibble showed that the intensity-dependent frequency shift in Compton scattering, which has a classical Doppler interpretation, also arises for a quantised photon beam \cite{Kib65}, and Frantz showed that the quantum-mechanical and semiclassical descriptions of an intense beam are equivalent under certain conditions \cite{Kib65b}.
	Berson gave the solution of the Dirac equation for one quantised monochromatic mode \cite{Ber69}; Fedorov and Kazakov added a constant magnetic field \cite{FK73}, and Bagrov and co-workers analysed the characteristic features of these exact solutions \cite{BBG73,Bag77}.
	These early solutions were written in coordinate representation, which obscures their structure.

	\subsubsection{The Budapest--Innsbruck--Szeged programme}
	\label{sec:budapest}
	The programme grew out of the study of free electrons in intense, quantised light, its aim being to describe multiphoton processes of free and bound electrons.
	Bergou and Varr\'o obtained the exact solutions for an electron coupled to a single quantised plane-wave mode in 1981 \cite{BV81a,BV81b}, by first applying a squeezing transformation, which removes the quadratic term (for its matrix elements see \cite{Var22}), followed by a momentum-dependent displacement, which is the quantum KH unitary of Eq.~(\ref{eq:U}) \cite{Var21}.
	The Bergou--Var\-r\'o solutions were given for both the non-relativistic and the relativistic electron: The non-relativistic solution was used to describe induced multiphoton bremsstrahlung \cite{BV81a}, and the relativistic one to describe nonlinear Compton scattering with the depletion of the driving mode included \cite{BV81b}.
	In these papers the exact solutions are obtained algebraically, which makes the structure more transparent than in the earlier coordinate-space treatments.
	Motivated by the Dirac-equation solutions of \cite{BV81b}, Gazazyan and Sherman analysed the photon-statistical aspects of the interaction \cite{GS89}, and Qu has recently studied nonlinear Compton scattering in detail, building on the explicit Fock-state discussion of depletion in \cite{BV81b,Qu26}.
	Ehlotzky's contemporary comment on the space-translation method at high intensities \cite{Ehl81} belongs to the same programme, as does Varr\'o's doctoral dissertation on harmonic generation and nonlinear Thomson scattering by a free electron \cite{Var83}.
	An essentially identical solution was published by Filipowicz soon after \cite{Fil85}, and Bergou and Ehlotzky \cite{BE86} later worked with electron-dressed quantised-field states at finite photon number, checking the Kroll--Watson limit at infinite photon number. 
	
	In 1993 Var\-r\'o and Ehlotzky \cite{VE93} derived, using a classical field, an integral equation for high-intensity multiphoton transition matrix elements that is partly based on the KH transformation.
	It contains the observation that if the whole Hamiltonian $\hat{\mathbf p}^2/2m+V(\hat{\mathbf r})$, and not only $\hat{\mathbf p}^2/2m$, is transformed out, then $V(\hat{\mathbf r}+\boldsymbol\alpha)-V(\hat{\mathbf r})$ remains as the perturbation, with the external and intermediate lines given by exact atomic-electron states.
	This work also derives the Lippmann--Schwinger equation with its solution and applies it to harmonic generation with a spherical binding potential. The later treatments of Ivanov and Kheifets \cite{IK05a,IK05b} use similar method.
	Later work returned to the quantised field: calculating entangled photon--electron wave packets built from quantised Volkov states, and the post-interaction entropy \cite{Var08,Var10}. A quantised strong-field Kramers--Heisenberg formula is given in \cite{Var21} offering a framework for HHG with arbitrary photon statistics. 
	The programme continues with the analytic solution for a charged particle in a quantised multimode field of Hack \emph{et al.}, which gives quantum corrections to the classical motion and a dependence of the wave-packet broadening on the field state \cite{Hack26}. 

	\subsubsection{The QED-Volkov scattering programme}
	In parallel, Guo and {\AA}berg \cite{GA88} and Guo, {\AA}berg and Crasemann \cite{GAC89} built a scattering theory of multiphoton ionisation in strong fields, treating the field quantum-mechanically with the quantised Volkov states as the basis. 
	The non-relativistic version was compared with other scattering-theoretical formulations by {\AA}berg \emph{et al.}\ \cite{ABC91}, who showed their equivalence, in the large-photon-number limit, to the semiclassical time-dependent S-matrix theory. 
	Gao, Shen and Eden \cite{GSE98,GSE00} and Gao \emph{et al.}\ \cite{GLFFG00} gave QED treatments of harmonic generation with quantised Volkov states. Gao, Guo and Wu treated resonances in above-threshold ionisation under a quantised driving field; the non-laser modes were included in refinements by Gao \emph{et al.}\ \cite{GGW00} and by Chen \emph{et al.}\ \cite{CCL03}.
	Later developments of this scattering theory for HHG are reported in \cite{Yu15}.

	\subsection{The space-translation method and dressed states}
	\label{sec:spacetrans}
	Henneberger introduced the classical space translation in 1968 as the basis of a method for describing nonperturbative multiphoton processes in atoms interacting with intense fields \cite{Hen68}.
	Henneberger's own references outline the context: Keldysh's tunnelling formula \cite{K65} and the second-order perturbation treatment of Gold and Bebb \cite{GB65}.
	On the shift transformation itself he remarked only that his result is ``somewhat similar to the result obtained by van Kampen'' \cite{vK51}, without mentioning the earlier quantised-field antecedents discussed.
	One new element in the paper is the time-averaging of the shifted potential, which Henneberger carried out for the harmonic oscillator. A closed form of the averaged Coulomb potential was obtained later in the school of Gavrila \cite{GavKam84,vdRKG88}.
	
	Henneberger's classical transformation has also been used, e.g., by Burke, Francken and Joachain, who combined it with an R-matrix--Floquet framework for the one-dimensional square well \cite{BFJ91}.
	Power and Thirunamachandran quantised the method in 1975, extending the space translation to a radiation field that is part of the dynamical system \cite{PT75}. The aim was to embed the method in QED in a deliberate way, as their references (Henneberger, Pauli--Fierz, Opechowski, Schwinger \cite{Sch48}) show.
	Pert's contemporary letter \cite{Pert75} treats atomic bound states in very strong fields. 
	Knight used the space-translation Hamiltonian to compute atomic level shifts in laser fields to order $e^2$, and found extensive cancellation among the terms \cite{Kn77}; this paper and Ehlotzky's comment \cite{Ehl81} kept the name ``space-translation method'' in use into the early 1980s.
	A relativistic generalisation of the space-translation method for atom–laser interaction was worked out in the thesis of Boca \cite{Boc07}.

	\subsubsection{Dressed atoms}
	The motivation of this line is the proper understanding of the cloud of virtual photons that dresses an atom even in its ground state. 
	The London school of Power and Thirunamachandran and the Palermo school are two branches of the same tradition: a recent perspective pairs ``Edwin Power and Thiru Thirunamachandran in London'' with ``Francesco Persico, Giuseppe Compagno and Roberto Passante in Palermo'' as the champions of atom dressing \cite{Bar24}, and the Palermo authors describe their own work, on atoms dressed by the vacuum field, as the outcome of a twenty-year collaboration led by Power \cite{CPP06}. For an authorative monograph on this topic, see \cite{Compagno1995}.
	
	\subsubsection{The coordinate-conditioned dual: polarons and dressed quasiparticles}\label{sec:polaron-line}
	The coordinate-conditioned dual of Eq.~(\ref{eq:U}) is the unitary often used in the polaron literature. It allows treatment of a slow electron dressed by the polarisation of a crystal at intermediate and strong coupling, where perturbation theory fails \cite{DA09}.
	The polaron concept goes back to Landau and to the strong-coupling theory of Pekar and of Landau and Pekar \cite{Lan33,Pek46,LP48}. For later developments, see \cite{DA09}.
	From a different direction, Lee, Low and Pines built on Tomonaga's intermediate-coupling method \cite{Tom47,LLP53}. Devreese and Alexandrov also trace the displacement unitary conditioned on the electron coordinate back to Tomonaga's one-particle transformation of 1947 \cite{DA09,Tom47}.
	
	In these approaches, the unitary trades a bare particle coupled to a bosonic mode for a \emph{dressed} particle: the particle together with a coherent cloud of the mode.
	In the classical KH frame the cloud is a classical field, and the dressing produces the KH-dressed binding potential \cite{Hen68}.
	In the quantised frame the dressing also renormalises the kinetic term, as the effective mass of Ashida \emph{et al.}\ shows \cite{ADI21} (Sec.~\ref{sec:ad}).
	This reading is ours: apart from Ashida \emph{et al.}\ \cite{ADI21} and Taylor \emph{et al.}\ \cite{TWH24} discussed in Sec.~\ref{sec:map}, we know of no paper in the polaron literature that states the KH connection explicitly.
	Nothing in the construction refers to the optical nature of the mode: the same displacement applies when the boson is a phonon rather than a photon, so polaron transformations are the same canonical construction in a different physical setting.

	\subsection{Cavity QED and polaritonic matter}
	The momentum-conditioned unitary reappears in cavity QED, where the ultrastrong-coupling regime makes the usual gauges and truncations fail and calls for a description valid at arbitrary coupling strength \cite{ADI21}.
	
	\subsubsection{Cavity and waveguide QED: the asymptotically decoupled frame}
	\label{sec:ad}
	
	The asymptotically decoupled (AD) frame of Ashida, \.{I}mamo\u{g}lu and Demler applies Eq.~(\ref{eq:U}) to the cavity-QED Hamiltonian.
	Light and matter decouple as the coupling becomes the dominant term, the effective length of the interaction decreases with the coupling, the electron acquires the effective mass $m_{\rm eff}=m[1+2(g/\omega_c)^2]$, and an electron in a periodic potential forms electron--polariton bands that become flat in the extremely strong coupling regime, where the Power--Zienau--Woolley frame fails \cite{ADI21}.
	The construction was extended to waveguide QED, with a coupled-cavity array as the example \cite{AIKD22}, and to periodic systems by the reciprocal AD (RAD) Hamiltonian, obtained from the $\mathbf p\cdot\mathbf A$ Hamiltonian by a unitary gauge transformation with shifts of the matter and photonic coordinates \cite{TWH24}.
	Zezyulin \emph{et al.}\ applied their quantised analogue of the KH transformation after a squeezing step, which moves the coupling from the electron kinetic energy to the scattering potential. The vacuum-dressed potential then supports a quasi-stationary polariton state in the ultrastrong-coupling regime. They cite the AD construction of Ashida \emph{et al.}\ for a similar use \cite{Zez22}.
	
	The frame also appears under other names: as the polaron frame in the monograph of Larson and Mavrogordatos, where the transformed Hamiltonian reads $\hat p^2/2m_{\rm eff}+V(x+\xi_g\hat\pi)+\Omega_g\hat b^\dagger\hat b$ \cite{JC22}, and as the asymptotic-decoupling transformation in a recent treatment of strongly coupled light--matter and electron--phonon systems \cite{Phu26}.
	The name ``polaron frame'' also denotes other, inequivalent transformations in the literature; it is listed here only where it means the AD frame.
	Related results on cavity-induced mass renormalisation have been derived from the \PF{} Hamiltonian without explicit use of the unitary, for free particles in multimode cavities and for a Fermi liquid containing virtual photons \cite{Wel25,Rok22}.

	\subsubsection{Polaritonic chemistry}
	\label{sec:qchem}
	The motivation of cavity (or QED, or polaritonic) chemistry is to modify chemical properties and reactivity by coupling molecules to the vacuum field of a cavity. 
	This calls for an ab initio description in which the field is included from the outset, since the matter-only picture of quantum chemistry is insufficient for molecules and materials whose electrons and nuclei are strongly coupled to confined field modes \cite{Fli17,Rug23}.
	
	Some major works of QED/cavity chemistry for atoms and molecules in cavities, from weak to strong coupling, are the work of Flick \emph{et al.}\ \cite{Fli17}, the perspective of Ruggenthaler \emph{et al.}\ on the QED light--matter description and its spectroscopies \cite{Rug18}, and the review of Ruggenthaler, Sidler and Rubio on polaritonic chemistry from ab initio QED \cite{Rug23}.
	In this literature, the name \PF{} enters through the non-relativistic QED Hamiltonian of the charged particles and the quantised field, described as well known since at least 1938 \cite{Rug23}.

	\section{Related constructions and scope}
	\label{sec:marginal}
	
	Beyond the quantised \KH{} framework to which this review is
	limited, two conceptually related approaches deserve mention.
	Welton explained the Lamb shift through the zero-point displacement of the electron \cite{Wel48}.
	His argument is in fact built on the \PF{} transformation: the transformation is applied explicitly, and footnote remarks that ``a similar transformation of the Hamiltonian seems to have been used by H.~A.~Kramers (unpublished)'' \cite{Wel48}.
	Only the second moment of the displacement enters the Lamb-shift estimate, but the displacement itself is the quiver amplitude of the \PF{} transformation in the vacuum field. Welton's argument is therefore an early application of the quantum \KH{} construction.
	Iafrate and Sokolov treated Bloch electrons driven by a classical homogeneous field using accelerated (instantaneous) Bloch states, with the quantised radiation field added separately \cite{IS24};
	their accelerated-Bloch frame plays a role analogous to a momentum translation. Their solution can be related to a fully quantum generalisation of Houston-states \cite{Houston1940}.

	As an outlook, let us mention that at the present, with high-intensity lasers being available, the study of many fundamental QED processes has come within reach.
	One concrete product of the construction surveyed here is the
	family of exact, analytical solutions of the type in
	\cite{BV81a,BV81b}; such solutions may serve as building blocks for theoretical calculations aimed at explaining new experimental results.
	Without attempting completeness, we mention a few works on extreme interactions, which use, to varying extents, semiclassical or quantised Volkov states \cite{DMHK12,HIK16,GMB22,Fedotov23}.
	In a recent paper by one of us, analytical mass formulae have been derived for the hypothetical X17 and E38 vector bosons \cite{Var24}, based on applying \cite{BV81b} to a joint system of charged uud and udd quarks.
	
	\section{Conclusion}
	
	The classical space translation now called the \KH{} transformation was introduced by Henneberger in 1968 \cite{Hen68}, but its quantised counterpart has much earlier antecedents: Bloch and Nordsieck (1937), Pauli and Fierz (1938) and Kramers (1948).

	The historical development traced in this review reveals several related, but largely independent, lines of research.
	The QED infrared line, the space-translation method of Power and Thirunamachandran, and the quantised Gordon--Volkov line, developed independently in strong-field quantum optics, all utilise the momentum-conditioned displacement of Eq.~(\ref{eq:U}).
	A further line, originating in the polaron literature, used the coordinate-conditioned dual, meeting the former lines  in more recent cavity-QED work.
	That the same unitary was found, used and renamed in each of these communities helps explain why the common structure behind the different names has become largely forgotten. Nevertheless, it is being redeveloped in new cavity-QED settings even currently.
	Rendering the common structure visible may spare the next generation of authors from rediscovering it under another name. We believe that supplying this lineage, which spans almost a century, is genuinely useful for the modern quantum-attophysics community.

	\ack{
		This research was supported by the National Research, Development and Innovation Office, Hungary ("Quantum Information National Laboratory of Hungary" Grant No. 2022-2.1.1-NL-2022-00004, "Frontline" Research Excellence Programme Grant No. KKP133827).
		The ELI ALPS project (GINOP-2.3.6-15-2015-00001) has been supported by the European Union and co-financed by the European Regional Development Fund.
	}
	
	\roles{ 
		Ákos Gombkötő: Conceptualization, Methodology, Investigation, Data curation, Writing — original draft. 
		Sándor Varró: Supervision, Investigation, Formal analysis, Writing — review \& editing. }

	\appendix
	
	\section{Note on priority}
	\label{sec:priority}
	
	To assess the historical priority of the quantum \KH{} construction, we distinguish between the specific problems for which its antecedent transformations were introduced. 
	The Z\"urich work of Pauli and Fierz ran in parallel with that of Bloch and Nordsieck: Pauli wrote to Heisenberg on 10 June 1937, before the Bloch--Nordsieck paper had appeared in print, that he and Fierz had been working ``on the same track'' \cite{Herm85,Blum15}, that is, on the infrared divergence.
	Kramers, in contrast, have been developing the transformation while writing the textbook in 1937 according to Dresden's biography \cite{Dre87}. He was motivated by the construction of an electron-structure-independent formulation where the electromagnetic self-energy is absorbed into the observable mass. For this, he needed a transformation to separate the ``bound'' and radiation photons.
	
	The two transformation papers of 1938 \cite{K38,PF38} grew out of these distinct problems, whose authors met at the Galvani bicentenary congress (Bologna, 18--21 October 1937). The papers appeared in the same volume of \emph{Il Nuovo Cimento}, but neither cites the other: Kramers's only reference to Pauli is a closing footnote, ``Vgl.\ Hrn.\ Pauli's Vortrag auf diesem Kongress'' \cite{K38}.
	Kramers later placed the two strands side by side himself \cite{K50}.
	The underlying correspondence (Pauli--Kramers, 1935--1938) is documented in the published Pauli letters \cite{Herm85}.
	
	Kramers, on the one hand, and the Bloch--Nordsieck and Pauli--Fierz quartet, on the other, may thus deserve equal credit for priority. That Kramers's transformation remained unpublished at the time is corroborated by Welton's 1948 footnote \cite{Wel48}. With this in mind, the compound name ``quantum Kramers--Henneberger'' may exaggerate the role of Henneberger.
	On fair naming, our suggestion is the following. Since the shift transformation itself predates Henneberger, as shown, attaching his name to it alone is difficult to justify.
	Henneberger's distinctive contribution is the time-averaging of the shifted potential (applied e.g. in \cite{VSFPBI2019,VSHSzPGFPBICA23}), and commemorating it by ``Henneberger phase averaging'' could be an accurate label. The name ``Kramers transformation'', used by Mittleman \cite{Mit93}, or ``Pauli--Fierz--Kramers'' transformation used by Cohen-Tannoudji, Dupont-Roc and Grynberg perhaps does more justice to this genealogy.

	\newcommand{\catdbl}{\specialrule{\lightrulewidth}{\aboverulesep}{1.6pt}\specialrule{\lightrulewidth}{0pt}{\belowrulesep}}
	\newcommand{\catsec}[1]{\midrule\multicolumn{3}{@{}l}{\textbf{#1}}\\\midrule}
	\newcommand{\catsecfirst}[1]{\multicolumn{3}{@{}l}{\textbf{#1}}\\\midrule}
	\newcommand{\catsub}[1]{\addlinespace[3pt]\multicolumn{3}{@{}l}{\textit{#1}}\\\cmidrule(lr){1-3}}
	
	\section{Catalog of the most relevant works}
	\small
	\begin{longtable}{@{}>{\raggedright\arraybackslash}p{4.7cm}>{\raggedright\arraybackslash}p{0.6cm}>{\raggedright\arraybackslash}p{9.6cm}@{}}
		\catdbl
		\textbf{Reference} & \textbf{Year} & \textbf{Role of the KH frame / alias}\\
		\catdbl
		\endhead
		\catsecfirst{Origins}
		\catsub{Soft photons}
		Bloch, Nordsieck \cite{BN37} & 1937 & Solution of Dirac-equation by displacement; finite emitted energy \\
		Nordsieck \cite{N37} & 1937 & Non-relativistic (Schr\"odinger) counterpart \\
		Glauber; Schwinger \cite{Gla51,Sch53} & 1951-1953 & Displacement operators generated by classical current; partly motivated by Bloch--Nordsieck \\
		\catsub{The \PF{} transformation}
		Pauli, Fierz \cite{PF38} & 1938 & \PF{} transformation; for treating the infrared problem \\
		Cohen-Tannoudji, Grynberg, Dupont-Roc \cite{CDG89,CDG92} & 1989, 1992 & ``Pauli--Fierz--Kramers transformation'' as the quantised Henneberger transformation \\
		Bach, Fr\"ohlich, Faupin, Sigal, Spohn; \cite{BFS98,Spohn04,FS14,Sig11} & 1998--2014 & Generalised \PF{} transformation; coordinate-conditioned \\
		\catsub{Identification of \PF{} as quantum \KH{}}
		Fring, Kostrykin, Schrader \cite{FKS96} & 1996 & Stabilisation bounds; noted that \PF{} corresponds to a quantum version of \KH{}\\
		Frasca \cite{Fra00} & 2000 & Equivalence for large photon number; notes atom--field entanglement \\
		Ivanov, Kheifets \cite{IK05a,IK05b} & 2005 & States that quantum KH is the \PF{} transformation \\
		\catsub{Contributions of Kramers and Opechowski}
		Kramers \cite{K38,K50,KCP,Ter98} & 1938--1998 & Dipole-approximation Hamiltonian with potential $U(\mathbf R_1-(e/m)\mathbf Z)$ \\
		Opechowski \cite{Och41} & 1941 & First-order term of the structure-independent Hamiltonian \\
		Oppenheimer \cite{Opp48} & 1948 & Credits Kramers and Bethe \\
		Welton \cite{Wel48} & 1948 & Lamb shift via the zero-point displacement of the electron; applies the \PF{} transformation; footnote credits Kramers \\
		van Kampen \cite{vK51} & 1951 & Thorough treatment of light scattering by Kramers's method \\
		Mittleman \cite{Mit93} & 1993 & Monograph using the name ``Kramers transformation''; high-order harmonic generation with KH-averaged potential \\
		\catsub{A semiclassical side line: low-frequency laser-assisted scattering}
		Low, Brown--Goble, Kroll--Watson, Kelsey--Rosenberg, \cite{Low58,BG68,KW73,KR79,Ros79} & 1958--1979 & Semiclassical soft-photon logic carried into laser-assisted scattering. Generalised low-frequency approximation; Low's bremsstrahlung approximation as a limiting case \\		
		\catsec{Quantised Gordon--Volkov states}
		Keldysh \cite{K65} & 1964 & Tunnelling formula for ionisation in a strong wave, contains nonrelativistic Volkov-solution \\
		Bebb, Gold \cite{BG66} & 1966 & Multiphoton ionisation of rare-gas atoms, treated perturbatively \\
		Faisal, Reiss \cite{Fai73,Rei80} & 1973-1980 & Absorption of laser photons by atoms; Volkov-based formulation \\
		\catsub{Early solutions}
		Kibble \cite{Kib65} & 1965 & Frequency shift shown to arise for a quantised beam too \\
		Frantz \cite{Kib65b} & 1965 & Quantum-mechanical vs.\ semiclassical description of an intense beam \\
		Berson \cite{Ber69} & 1969 & Relativistic solution with one quantised mode; coord. representation \\
		Bagrov \emph{et al.} \cite{BBG73,Bag77} & 1973-1977 & Quantised Gordon--Volkov states; characteristic features \\
		Fedorov, Kazakov \cite{FK73} & 1973 & Quantised plane wave plus constant magnetic field \\
		\catsub{The Budapest--Innsbruck--Szeged programme}
		Bergou, Var\-r\'o \cite{BV81a,BV81b} & 1981 & Exact (non-relativistic and relativistic) solution of electron plus one quantised mode; algebraic form \\
		Bergou, Ehlotzky \cite{BE86} & 1986 & Dressed quantised-field states; Kroll--Watson limit \\
		Var\-r\'o, Ehlotzky \cite{VE93} & 1993 & Integral equation based on the KH transformation; semiclassical \\
		Varró \cite{Var08,Var10} & 2008-2010 & Entangled electron--photon wave packets; entropy remnants \\
		Varró \cite{Var21} & 2021 & ``Quantum analogon'' of the KH potential; $\ahat=\sum_k\ahat_k$ \\
		Varró \cite{Var22} & 2022 & Squeezing-operator matrix elements in Gegenbauer form \\
		Hack \emph{et al.} \cite{Hack26} & 2026 & Analytic multimode wave-packet extension \\
		Qu \cite{Qu26} & 2026 & Nonlinear Compton scattering in a quantised pump \\
		\catsub{The QED-Volkov scattering programme}
		Guo, {\AA}berg, Crasemann \cite{GA88,GAC89,ABC91,GAC91} & 1988--1991 & QED Volkov scattering theory; comparison with other scattering formulations \\
		Gazazyan, Sherman \cite{GS89} & 1989 & Photon-statistical aspects of the interaction \\
		Gao, Shen, Eden \cite{GSE98,GSE00} & 1998--2000 & QED Volkov states used for HHG \\
		Guo, Freeman, Wu; Chen \emph{et al.}; Gao \emph{et al.} \cite{GGW00,GLFFG00,Chi00,CCL03} & 2000--2003 & Volkov--Coulomb formalism; non-perturbative QED modeling of high-harmonic generation \\
		Guo, Yu \emph{et al.} \cite{Guo13,Yu15} & 2013-2015 & Later developments of the QED-Volkov scattering theory \\
		
		\catsec{The space-translation method and dressed states}
		Henneberger \cite{Hen68} & 1968 & Classical-field space translation \\
		Power, Thirunamachandran \cite{PT75,PT75b} & 1975 & Space translation with the radiation field as dynamical system \\
		Pert, Knight \cite{Pert75,Kn77} & 1975-1977 & Atomic bound states and level shifts in strong fields \\
		Ehlotzky; Ferrante, Leone \cite{Ehl81,PRA26} & 1981-1982 & Space-translation method at high intensities; ``KH space-translation method'' \\
		Gavrila, Kaminski, Pont, van de Ree;  \cite{GavKam84,vdRKG88,Gavrila,Pont} & 1984--2002 & High-intensity atomic stabilisation programme; early use of ``\KH{}'' name \\
		Burke, Francken, Joachain \cite{BFJ91} & 1991 & Henneberger's transformation in an R-matrix--Floquet framework \\
		Boca \cite{Boc07} & 2007 & Relativistic generalisation of the space-translation method \\
		\catsub{Dressed atoms}
		Compagno, Passante,Persico \cite{Compagno1995} & 1995 & Authoritative monograph on dressed atoms \\
		Barnett \emph{et al.}; Compagno, Passante, Persico \cite{Bar24,CPP06} & 2006-2024 & Perspective on the London and Palermo schools of atom dressing  \\
		\catsub{The coordinate-conditioned dual: polarons and dressed quasiparticles}
		Landau, Pekar \cite{Lan33,Pek46,LP48} & 1933-1948 & Polaron concept; strong-coupling theory \\
		Tomonaga \cite{Tom47} & 1947 & Intermediate-coupling (field-reaction) method \\
		Bogolyubov, Tyablikov \cite{BT49} & 1949 & Canonical-transformation method for strong coupling \\
		Lee, Low, Pines \cite{LLP53} & 1953 & LLP transformation; coordinate-conditioned \\
		Fr\"ohlich \cite{Fro54} & 1954 & Continuum polaron theory \\
		Devreese, Alexandrov \cite{DA09} & 2009 & Review of Fr\"ohlich polaron \\
		\catsec{Cavity QED and polaritonic matter}
		\catsub{Cavity and waveguide QED: the asymptotically decoupled frame}
		Ashida \emph{et al.}; Rokaj \emph{et al.} \cite{ADI21,AIKD22,Rok22} & 2021--2022 & Asymptotically decoupled frame: momentum-conditioned; cavity-induced mass renormalisation; waveguide extension \\
		Zezyulin \emph{et al.} \cite{Zez22} & 2022 & ``Quantised analogue'' of KH in a cavity \\
		Taylor, Weight, Huo \cite{TWH24} & 2024 & Reciprocal AD (RAD) Hamiltonian for periodic systems \\
		Larson, Mavrogordatos \cite{JC22} & 2024 & Polaron frame \\
		Nguyen Thanh Phuc \cite{Phu26} & 2026 & Asymptotic-decoupling transformation of cavity QED \\
		\catsub{Polaritonic chemistry}
		Flick \emph{et al.} \cite{Fli17} & 2017 & Atoms and molecules in cavities, QED chemistry; \PF{} Hamiltonian as the starting point \\
		Ruggenthaler \emph{et al.} \cite{Rug18} & 2018 & QED --matter description and its spectroscopies \\
		Ruggenthaler, Sidler, Rubio \cite{Rug23} & 2023 & Polaritonic chemistry from ab initio QED \\
		\bottomrule
	\end{longtable}
	\normalsize
	
	\bibliographystyle{iopart-num}

\end{document}